\documentclass[12pt]{article}
\usepackage[a4paper,margin=2.5cm]{geometry}
\usepackage{amsmath,amssymb,amsthm}
\usepackage{thmtools,thm-restate}
\usepackage[round,authoryear]{natbib}
\setcitestyle{aysep={}}
\usepackage{mathptmx}
\usepackage{caption}
\usepackage{booktabs,array}
\usepackage{graphicx}
\usepackage{xurl}
\usepackage[hidelinks,hyperfootnotes=false]{hyperref}
\usepackage{setspace}
\usepackage[section]{placeins}
\theoremstyle{definition}
\newtheorem{definition}{Definition}
\theoremstyle{remark}

\newcommand{\E}{\mathbb{E}}

\newcommand{\dd}{\,\mathrm{d}}
\newcommand{\cdr}{\mathrm{CDR}}
\newcommand{\drr}{\mathrm{DRR}}

\title{The rise and fall of the gap between\\crude and life-table death rates}
\author{Alec Morton\\[2pt] \small Saw Swee Hock School of Public Health, National University of Singapore}
\date{30 November 2026}

\begin{document}
\maketitle
\thispagestyle{empty}
\newpage

\begin{abstract}
\noindent The life-table death rate (LDR), the reciprocal of life expectancy, usually exceeds the crude death rate (CDR). In this sense, life expectancy over-predicts the number of deaths. Over the demographic transition the gap first widens, then narrows. We explain the mechanism underlying this dynamic using the concept of a population \emph{younger than its life table} (YTILT). Being YTILT in adulthood widens the gap, since death rates rise with age at this life stage. Early in the transition, falling mortality ages the life table faster than the population, the adult population becomes YTILT and the gap widens. As fertility falls, the population becomes older than its life table up to progressively higher ages, and the gap narrows. It closes only when the crossing age is high, because death rates curve upwards with age. We test the theory on 161 countries and areas in 1950--2023, on Japan, and on projections to 2100.

\medskip
{\sloppy\noindent\textbf{Keywords:} crude death rate; life expectancy; death rate ratio; life-table population; stochastic orders; demographic transition; population ageing\par}
\end{abstract}

\newpage
\section{Introduction}\label{sec:intro}

Life expectancy at birth, $e_0$, is the most widely reported summary of mortality, and its reciprocal is the crude death rate of the stationary population described by the period life table. In an actual population the crude death rate (CDR) differs from $1/e_0$ because the age distribution differs from that of the stationary population. \citet{liang2023} found that the CDR was below $1/e_0$ in about 95 per cent of the population-years that they examined, so that life expectancy nearly always over-predicts the number of deaths. We call $1/e_0$ the \emph{life-table death rate} (LDR). We measure the gap between the two rates by the \emph{death rate ratio} (DRR), the CDR divided by the LDR, or equivalently the CDR times $e_0$, which is the number of deaths divided by the number that life expectancy predicts.

\begin{figure}[!htbp]
\centering
\includegraphics[width=0.95\textwidth]{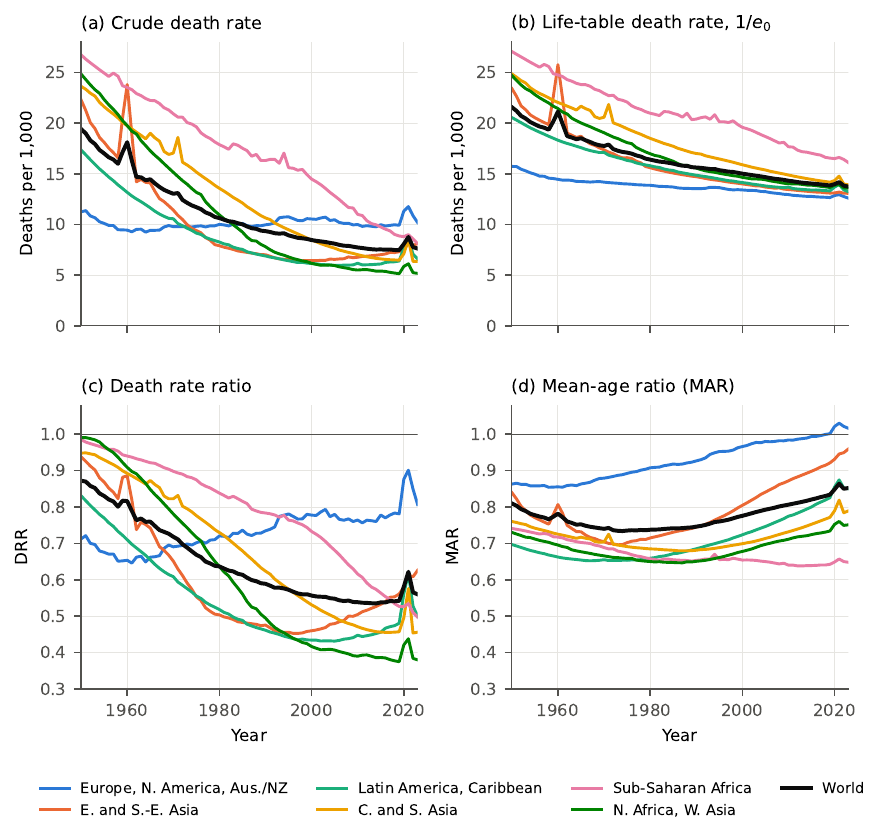}
\caption{Death rates, death rate ratio and mean-age ratio by region, 1950--2023.}\label{fig:regions}
\end{figure}

Looking at the DRR over time reveals a pronounced pattern of fall and rise in the course of the demographic transition. Figure~\ref{fig:regions} provides the data to substantiate this claim and also provides some preliminary insights into the structural drivers. Each regional or world series is the population-weighted mean of the national values. Panel~(a) shows that the CDR fell in every region in the decades after 1950 and has since risen again in the regions where the demographic transition came first. Panel~(b) shows that the LDR, which started at or above the CDR, has fallen steadily everywhere, and in most regions less steeply than the CDR. Panel~(c) shows the DRR. It fell slightly and then rose in the most developed regions, fell and then levelled off or recovered in the regions in the middle of the development spectrum, and is still falling in Sub-Saharan Africa. This suggests that the DRR follows a U-shaped course over the demographic transition, a course so long that no region has yet completed it. Panel~(d) shows the ratio of the mean age of the population to that of its life-table population, which we call the \emph{mean-age ratio} (MAR). The MAR also follows a U shape, but a much shallower one. This is partly because the mean-age gap adds up the differences in the shares above each age with the same weight at every age. The DRR instead weights them by the rise in the death rate, which is steepest at the old ages. The MAR U curve also bottomed out decades before the DRR, since a fall in births raises the mean age at once but raises the DRR substantially only when the large cohorts born before the fall reach old age.

This paper explains this pattern with a theory that rests on the concept of a population that is \emph{younger than its life table} (YTILT), in the sense that it has no more than its life-table share above each age \citep{morton2026a}. In the terms of stochastic dominance, the age distribution of the life-table population then dominates that of the actual population. Two forces tend to make a population YTILT. First, growing numbers of births give it more young people than its life table, and second, falling mortality thins its elderly tail, since today's elderly lived through the higher mortality of the past. Since death rates fall with age in childhood and rise with age in adult life, being YTILT in childhood raises the CDR relative to the LDR, while being YTILT at older ages lowers it. Early in the transition mortality falls first, so that the life table ages faster than the population, and falling child mortality weakens the offset from childhood, so that the DRR falls. Later, as fertility declines, the population ceases to be YTILT, first at young ages and then at progressively older ones. It then has more people than its life table above each age up to a crossing age and fewer above each age beyond it, and in the data the DRR rises with the crossing age. Because death rates rise ever more steeply with age, the shortfall above the crossing typically outweighs the surplus below it until the crossing age is high, so that the DRR reaches one only late in the process. We make these statements precise and test them on 161 countries and areas in the World Population Prospects (WPP) 2024 from 1950 to 2023, on Japan from 1947 to 2024, and on the WPP projections to 2100.

Section~\ref{sec:classes} reviews the literature, including the argument of \citet{liang2023}, and then sets out the classes, which compare each population with its life table as a whole. It illustrates the classes with Japan and shows how much of the regularity they explain across countries. Section~\ref{sec:disagg} develops the decomposition, which splits DRR minus one into a childhood term and two adult terms, and applies it to Japan and to the international data. Section~\ref{sec:projections} carries the account forward to 2100, and Section~\ref{sec:conclusion} concludes. Appendix~\ref{app:proofs} gives the proofs, and Appendices~\ref{app:data} and~\ref{app:lists} give details of the data and computations.

\section{Comparing a population with its life table}\label{sec:classes}\label{sec:background}\label{sec:liang}

\subsection{Earlier work}\label{sec:lit}

Formal demography has long compared a population with the stationary population of its life table, the population that constant numbers of births and the current death rates would eventually produce. In a stationary population the crude birth and death rates both equal $1/e_0$, and the mean age equals the mean remaining life expectancy \citep{ryder1975,kim1989,goldstein2009,vaupel2009}. In an actual population the gap between the CDR and the LDR is the composition effect in the decomposition of \citet{kitagawa1955} with the life-table population as the standard. It can be computed for any population whose death rates are known at every age.

\citet{liang2023} asked why the CDR is almost always below the LDR. They wrote the age distribution of the population as a power of the stationary age distribution and derived, from a linear approximation, the sensitivity of the CDR to small departures from stationarity at each age. They argued that the gap arises from the population's departure from stationarity, and in particular from the bulge in its age distribution at ages 10 to 50, where mortality is low. With Swedish data since 1751 they showed the difference between the CDR and the LDR falling during the transition and rising again after about 1950. They also observed that the exceptions to the regularity occur where life expectancy is very low, where they suggested that data on the elderly may be poor, or very high, where long-term low fertility produces age structures dominated by older people. We agree that it is the departure from stationarity that matters, and that the concentration of the population at young adult ages is part of the story. Their analysis rests on a local approximation, and it summarises the departure by its overall size, through the Kullback--Leibler distance between the two age distributions. The present paper adds an exact decomposition of the DRR, conditions on the age distribution that settle the sign of the gap, and an account in which the exceptions at the two ends of the transition are stages of a single course.

Our theory builds on \citet{morton2026a}, who introduced the classes used here and compared crude and life-table rates of years lived with disability. That paper applied the classes to healthy life expectancy (HALE) and to the morbidity gap, which is the difference between life expectancy and HALE. The present paper extends the comparison to death rates, whose schedule falls with age in childhood and rises in adult life, and shows how it explains the course of the DRR over the demographic transition.

\subsection{The life table, the population and the classes}\label{sec:basics}

We now restate this framework, and Table~\ref{tab:notation} lists the notation used throughout.

\begin{table}[!htbp]
\centering
\small
\caption{Notation and terms.}\label{tab:notation}
\begin{tabular}{@{}>{\raggedright\arraybackslash}p{0.21\textwidth}>{\raggedright\arraybackslash}p{0.62\textwidth}>{\raggedright\arraybackslash}p{0.1\textwidth}@{}}
\toprule
Symbol or term & Meaning & Defined in\\
\midrule
\multicolumn{3}{@{}l}{\emph{Life table and population}}\\
$\omega$ & Oldest age & Def.~\ref{def:basics}\\
$S(a)$ & Probability of surviving from birth to age $a$ & Def.~\ref{def:basics}\\
$\mu(a)$ & Death rate at age $a$ & Def.~\ref{def:basics}\\
$e_0$ & Life expectancy at birth, $\int_0^\omega S$ & Def.~\ref{def:basics}\\
$T(a)$ & Person-years lived beyond age $a$ per birth, $\int_a^\omega S$ & Def.~\ref{def:basics}\\
$A$ & Age of a member of the life-table population, whose density is $S/e_0$, drawn at random & Def.~\ref{def:basics}\\
$\E$ & Expectation over $A$ & Def.~\ref{def:basics}\\
$c(a)$ & Age density of the population & Def.~\ref{def:basics}\\
$C(a)$ & Distribution function of the population & Def.~\ref{def:basics}\\
\addlinespace
\multicolumn{3}{@{}l}{\emph{Comparisons and classes}}\\
$D(v)$ & Share of the population older than $v$ minus the share of the life-table population older than $v$ & \eqref{eq:D}\\
$J(v)$ & Old years per head beyond $v$ in the population minus those in the life-table population & \eqref{eq:Jdef}, \eqref{eq:J}\\
$J(0)$ & Mean-age gap: mean age of the population minus $\E[A]$ & \eqref{eq:J}\\
MAR & Mean-age ratio: mean age of the population divided by $\E[A]$ & Sec.~\ref{sec:intro}\\
YTILT & \emph{Younger than the life table}: $D\le0$ at every age & Def.~\ref{def:classes}\\
OTILT & \emph{Older than the life table}: $D\ge0$ at every age & Def.~\ref{def:classes}\\
FOYTILT & \emph{Fewer old years than the life table}: $J\le0$ at every age & Def.~\ref{def:classes}\\
MOYTILT & \emph{More old years than the life table}: $J\ge0$ at every age & Def.~\ref{def:classes}\\
`only' & In a class but not in the narrower one & Sec.~\ref{sec:basics}\\
No class & In none of the four classes & Def.~\ref{def:classes}\\
YTILT up to $x$ & $D\le0$ at every age up to $x$ & Def.~\ref{def:classes}\\
OTILT up to $x$ & $D\ge0$ at every age up to $x$ & Def.~\ref{def:classes}\\
YTILT from $d$ & $D\le0$ at every age from $d$ & Sec.~\ref{sec:crossing}\\
$d$ & Crossing age: $D\ge0$ below it and $D\le0$ above it & Sec.~\ref{sec:crossing}\\
\addlinespace
\multicolumn{3}{@{}l}{\emph{Rates and the decomposition}}\\
$y$ & Age-specific rate schedule & Sec.~\ref{sec:rates}\\
$\bar y$ & Crude rate of $y$, $\int_0^\omega cy$ & Sec.~\ref{sec:rates}\\
$\E[y(A)]$ & Life-table rate of $y$ & Sec.~\ref{sec:rates}\\
CDR & Crude death rate, $\int_0^\omega c\mu$ & Sec.~\ref{sec:basics}\\
LDR & Life-table death rate, $1/e_0$ & Sec.~\ref{sec:basics}\\
DRR & Death rate ratio, $\cdr/\mathrm{LDR}=\cdr\times e_0$ & \eqref{eq:drr}\\
$x$ & Age at which the death rate is lowest & Prop.~\ref{prop:decomp}\\
Childhood term & The part of $\drr-1$ from ages up to $x$ & \eqref{eq:decomp}\\
Adult term & The part of $\drr-1$ from ages above $x$ & \eqref{eq:decomp}\\
Adult surplus term & The part of the adult term from ages at which $D>0$ & \eqref{eq:decomp}\\
Adult shortfall term & The part of the adult term from ages at which $D<0$ & \eqref{eq:decomp}\\
\addlinespace
\bottomrule
\end{tabular}
\end{table}

\begin{definition}[Life table and population]\label{def:basics}
A \emph{life table} is a function $S$ on $[0,\omega]$, with $\omega<\infty$, that is absolutely continuous and nonincreasing, positive on $[0,\omega)$, with $S(0)=1$ and $S(\omega)=0$, and with death rate $\mu=-S'/S$, defined at almost every age. Life expectancy at birth is $e_0=\int_0^\omega S$, and $T(a)=\int_a^\omega S$. The \emph{life-table population} has age density $S/e_0$. We write $A$ for the age of a member drawn from it at random, so that $\Pr(A>a)=T(a)/e_0$, and $\E$ for expectation over $A$. The \emph{population} at the date considered has a continuous age density $c$ on $[0,\omega)$ and distribution function $C$.
\end{definition}

The crude death rate is $\cdr=\int_0^\omega c\mu$ and the life-table death rate is $\mathrm{LDR}=1/e_0$, which is the CDR of the life-table population, since $\int_0^\omega S\mu=-\int_0^\omega S'=S(0)-S(\omega)=1$. The death rate ratio is
\begin{equation}\label{eq:drr}
\drr=\frac{\cdr}{\mathrm{LDR}}=e_0\,\cdr ,
\end{equation}
so that $\drr-1=e_0(\cdr-\mathrm{LDR})$. Hence the CDR equals the LDR, and the DRR equals one, when the population is stationary.

For each age $v\in[0,\omega]$ let
\begin{equation}\label{eq:D}
D(v)=1-C(v)-\frac{T(v)}{e_0},
\end{equation}
so that $D(v)$ is the share of the population older than $v$ minus the corresponding share of the life-table population, and let
\begin{equation}\label{eq:Jdef}
J(v)=\int_v^\omega D(a)\dd a.
\end{equation}
By Tonelli's theorem,
\begin{equation}\label{eq:J}
J(v)=\int_v^\omega(a-v)c(a)\dd a-\E\big[(A-v)^+\big],
\end{equation}
so that $J(v)$ compares the average number of years by which members of the two populations exceed age $v$, that is, their old years per head beyond $v$. In particular $J(0)$ is the mean age of the population minus $\E[A]$, which we call the mean-age gap. Both functions are zero at $\omega$, and $D(0)=0$.

\begin{definition}[Classes]\label{def:classes}
The population is \emph{younger than its life table} (YTILT) if $D(v)\le0$ for every $v$, and it has \emph{fewer old years than its life table} (FOYTILT) if $J(v)\le0$ for every $v$. It is \emph{older than its life table} (OTILT) if $D(v)\ge0$ for every $v$, and it has \emph{more old years than its life table} (MOYTILT) if $J(v)\ge0$ for every $v$. A population in none of the four classes is in \emph{no class}. For an age $x$, the population is \emph{YTILT up to age $x$} if $D(v)\le0$ for every $v\le x$, and \emph{OTILT up to age $x$} if $D(v)\ge0$ for every $v\le x$.
\end{definition}

The classes come from the theory of stochastic orders \citep{shaked2007}. YTILT and OTILT say that the age distribution of the population is smaller or larger than that of its life-table population in the usual stochastic order, which is first-order stochastic dominance. FOYTILT and MOYTILT say that it is smaller or larger in the increasing convex order, a weaker, second-order form of dominance that compares old years per head beyond each age. By~\eqref{eq:Jdef}, every YTILT population is FOYTILT and every OTILT population is MOYTILT. We call YTILT and FOYTILT the \emph{younger classes}, and OTILT and MOYTILT the \emph{older classes}. We report each population under the narrowest class it belongs to, so that ``FOYTILT only'' means FOYTILT but not YTILT. The older classes are rare in the data, but they mark the end of the course that ageing populations follow, as Section~\ref{sec:crossing} shows.

\subsection{Crude and life-table rates}\label{sec:rates}

Let $y$ be a nonnegative age-specific rate schedule on $[0,\omega)$ with a finite crude rate $\bar y=\int_0^\omega cy$ and a finite life-table rate $\E[y(A)]$, which is the rate that the same schedule would give in the life-table population. If $y$ is nondecreasing or nonincreasing, then
\begin{equation}\label{eq:key}
\bar y-\E[y(A)]=\int_{(0,\omega)}D(v)\dd y(v),
\end{equation}
where the integral is with respect to the increments of $y$, which are negative where $y$ falls. The identity follows from writing $y$ as a mixture of steps $\mathbf 1\{a\ge v\}$, whose crude rate minus life-table rate is $D(v)$ (Appendix~\ref{app:proofs}). It says that the gap between the two rates adds up, over ages, the difference between the shares of the two populations above each age, weighted by the change in the schedule at that age.

\begin{restatable}[Crude and life-table rates]{proposition}{proprates}\label{prop:rates}
\begin{enumerate}\itemsep0pt
\item[(a)] The population is YTILT if and only if $\bar y\le\E[y(A)]$ for every nondecreasing $y$, and if and only if $\bar y\ge\E[y(A)]$ for every nonincreasing $y$. It is OTILT if and only if $\bar y\ge\E[y(A)]$ for every nondecreasing $y$, and if and only if $\bar y\le\E[y(A)]$ for every nonincreasing $y$.
\item[(b)] The population is FOYTILT if and only if $\bar y\le\E[y(A)]$ for every nondecreasing convex $y$, and it is MOYTILT if and only if $\bar y\ge\E[y(A)]$ for every nondecreasing convex $y$.
\end{enumerate}
\end{restatable}

Appendix~\ref{app:proofs} gives short proofs based on~\eqref{eq:key}. The parts of~(a) for nonincreasing schedules say that the condition that keeps the crude rate of a rising schedule below its life-table rate also keeps the crude rate of a falling schedule above it. This is because a population with more than its life-table share below each age gives more weight to the ages where a falling schedule is high.

With $y=\mu$ the crude rate is the CDR and the life-table rate is the LDR, so that Proposition~\ref{prop:rates} bears directly on the DRR. If death rates rose with age at every age, the DRR would be at most one in every YTILT population and at least one in every OTILT population, whatever the level and shape of the death rates. If death rates also rose at an increasing rate, the same would hold for FOYTILT and MOYTILT populations. Death rates do rise with age over most of life, roughly exponentially in adult life \citep{preston2001}, but they fall with age in childhood, so that the explanation of the DRR that the classes give need not hold in every population. Sections~\ref{sec:japanclasses} and~\ref{sec:groups} show how far it goes, first in Japan and then across countries.

\subsection{The classes in Japan}\label{sec:japanclasses}

We first illustrate the classes with Japan, which shows how they play out in a single population over the whole transition. We use the population exposures and period life tables of the Human Mortality Database (HMD) for both sexes combined from 1947 to 2024 \citep{hmd2025}. We rebuild each life table from the published death rates and average years lived in the year of death, and life expectancy then differs from the published value by at most 0.007 years (Appendix~\ref{app:data}). The open interval starts at 110, and we report the classes up to age 100, since before 1982 the comparisons above 100, where the data are least reliable, take the population out of the class YTILT in most years.

\begin{figure}[!htbp]
\centering
\includegraphics[width=0.72\textwidth]{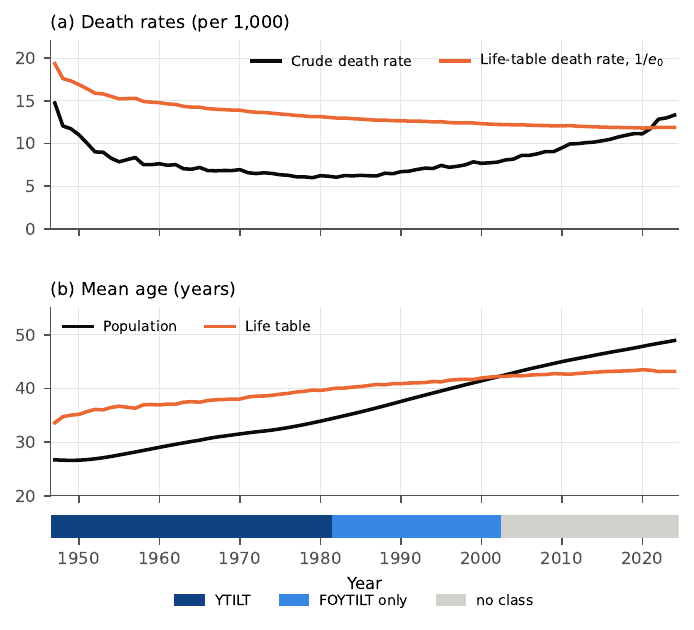}
\caption{Death rates, mean ages and class up to age 100, Japan, 1947--2024.}\label{fig:japan0}
\end{figure}

\begin{figure}[!htbp]
\centering
\includegraphics[width=\textwidth]{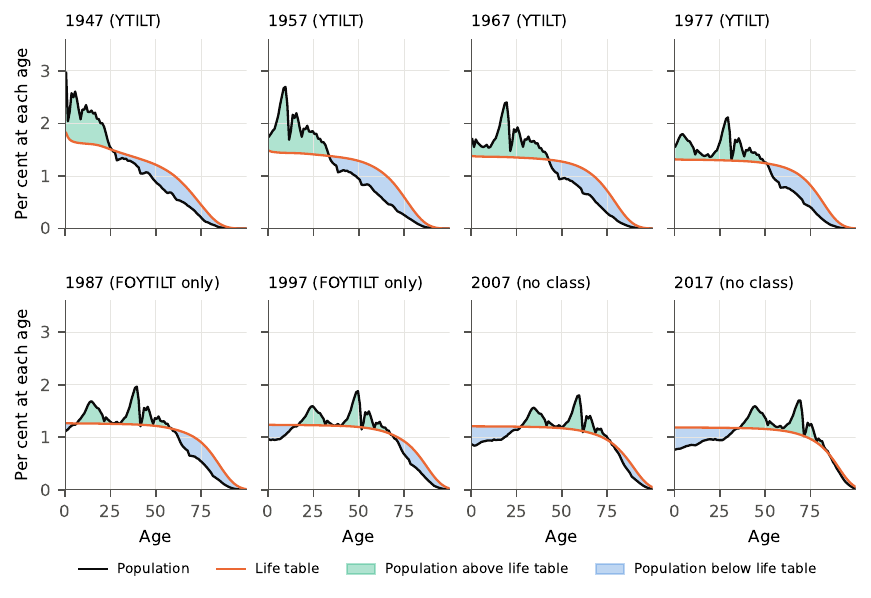}
\caption{Age distributions of the population and the life-table population, with the class up to age 100, Japan, 1947--2017.}\label{fig:japancurves}
\end{figure}

Panel~(a) of Figure~\ref{fig:japan0} shows that the gap between Japan's LDR and CDR first widened and then narrowed, until the CDR passed the LDR in 2022. Panel~(b) shows a similar pattern for the two mean ages. Their gap was widest in the early 1950s, while that between the death rates stayed close to its widest until about 1980, and the mean ages crossed in 2003, nearly two decades before the death rates did. The strip beneath the panels shows the class up to age 100. Japan was YTILT up to age 100 until 1981 and FOYTILT up to age 100 until 2002. Throughout these years the DRR stayed below one, as Proposition~\ref{prop:rates} leads one to expect, since death rates in Japan rise with age above about age 10 and their fall with age in childhood mattered little after the 1950s. The end of FOYTILT coincides with the crossing of the mean ages, for a reason that Proposition~\ref{prop:single} in Section~\ref{sec:crossing} explains. Figure~\ref{fig:japancurves} shows how the age distributions of the population and of its life table changed over the decades. The life table aged, as its distribution flattened and its decline moved to older ages. Over the same decades the ages at which the population lay above its life table (green) moved from childhood to progressively older ages. The population fell below its life table at the youngest ages (blue) from the 1980s, and its shortfall at the oldest ages narrowed.

\subsection{The classes across countries}\label{sec:groups}\label{sec:drr}

We now ask how far the classes account for the DRR across countries. We use the WPP 2024 estimates of death rates and population by single year of age for both sexes combined, with an open interval at age 100 \citep{un2024,wpp2024pkg}. These are available for 236 countries and areas from 1950 to 2023, which gives 17,464 country-years. For each country-year we build a period life table from the death rates and compare it with the population at mid-year. Across all of these country-years the DRR is below one in 95.1 per cent, close to the 95.4 per cent that \citet{liang2023} found in the 2022 revision of WPP.

Like \citet{liang2023}, we weight each country-year equally when we count cases. Very small populations, whose estimates rest on little data and whose age structures are often shaped by migration, would then count as much as large ones. For the counts and tables we therefore use a main sample of the 161 countries and areas with at least 1 million inhabitants in 2023, which held 99.8 per cent of the world's population and give 11,914 country-years. We also report results for the 7,151 country-years of the main sample in which the population was at least 5 million.

Table~\ref{tab:groups} shows that 77.0 per cent of the country-years are YTILT, and that the DRR is below one in 96.1 per cent of these. Proposition~\ref{prop:rates} guarantees this only for death rates that rise with age at every age, and the exceptions show where that assumption fails. All of the YTILT country-years with a DRR of at least one have a life expectancy below 50 years, and most are from before 1970. In these populations death rates fall steeply with age in childhood, and the population's excess of young children over its life table, at ages where death rates are high, outweighs its shortfall at old ages. Another 11.4 per cent of country-years are FOYTILT only, and their DRR is below one even more often, in 99.4 per cent of cases. Only 21 country-years are in one of the older classes, and in all but one of them the DRR is at least one. Twelve of these are years of the COVID-19 pandemic, and all but one of the rest are other years of crisis mortality, such as Korea in 1950--51, Cambodia in 1975--76 and Rwanda in 1994. In such years the life table reflects the crisis, while the population still holds the survivors of earlier years. The remaining 11.4 per cent of country-years are in no class, and their DRR is below one in 80.2 per cent of them. A DRR below one therefore goes with being in a younger class far more often than with being in no class or in an older class.

\begin{figure}[!htbp]
\centering
\includegraphics[width=0.72\textwidth]{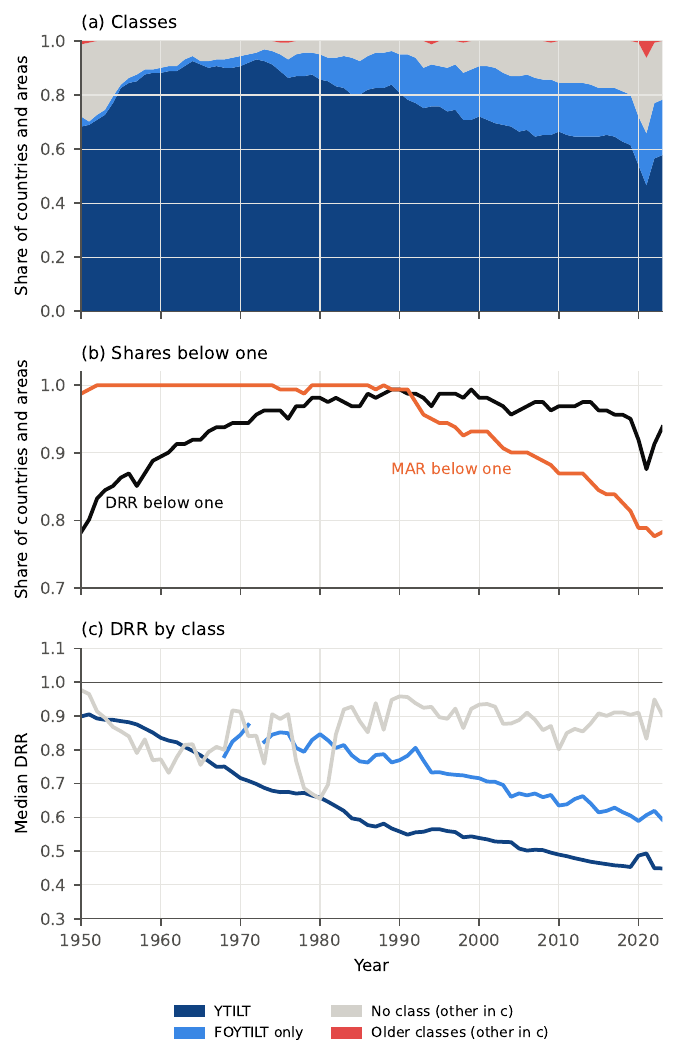}
\caption{Classes, shares below one and the DRR by class, main sample, 1950--2023.}\label{fig:wppclasses}
\end{figure}

\begin{table}[!htbp]
\centering
\small
\caption{Classes of population, main sample, 1950--2023.}\label{tab:groups}
\begin{tabular}{@{}lrrrrr@{}}
\toprule
Class & Country- & Share & Share, populations & DRR below & Median $e_0$\\
 & years & (\%) & of 5 million or & one (\%) & (years)\\
 & & & more (\%) & &\\
\midrule
YTILT & 9,179 & 77.0 & 74.6 & 96.1 & 61.8\\
FOYTILT only & 1,360 & 11.4 & 13.8 & 99.4 & 76.4\\
No class & 1,354 & 11.4 & 11.4 & 80.2 & 64.7\\
MOYTILT only & 6 & 0.1 & 0.0 & 0.0 & 70.3\\
OTILT & 15 & 0.1 & 0.2 & 6.7 & 71.4\\
\midrule
All & 11,914 & 100.0 & 100.0 & 94.5 & 64.4\\
\bottomrule
\end{tabular}
\end{table}

Figure~\ref{fig:wppclasses}(a), in which the two older classes are combined, shows how these shares have changed. The share of country-years that are YTILT rose from 79 per cent in the 1950s to 90 per cent in the 1960s and has since fallen with fertility, to 54 per cent in 2020--23. The share that are FOYTILT only rose from 2 per cent in the 1950s to 20 per cent in 2020--23. The share in no class fell from 19 per cent in the 1950s to 5 per cent in the 1970s and then rose, to 17 per cent in the 2010s and 25 per cent in 2020--23. Panel~(b) shows that over the same decades the share with a DRR below one rose from 84.5 per cent in the 1950s to 98.6 per cent in the 1990s. It has since fallen to 91.1 per cent in 2020--23, with a low of 87.6 per cent in 2021. The share with a MAR below one was close to 100 per cent until about 1990 and then fell steadily, to 78.4 per cent in 2020--23. As in Figure~\ref{fig:regions}(d), the MAR responded to the ageing of populations decades before the DRR.

Panel~(c) of Figure~\ref{fig:wppclasses} shows, for each year, the median DRR among the country-years in each class. The country-years in no class and in the older classes are combined as other, and a median is shown wherever a group has at least five country-years. Within the class YTILT the median DRR fell from 0.90 in 1950 to 0.45 in 2023, so that the fall of the DRR took place within this class. The median DRR of the country-years that are FOYTILT only also fell, from 0.85 in 1980 to 0.59 in 2023.

\section{The decomposition}\label{sec:disagg}

The classes compare the population with its life table as a whole. However, as Figure~\ref{fig:wppclasses}(c) shows, there can be considerable variation within a class, as well as pronounced changes over time. To get more insight, we break the DRR into its component terms. The decomposition splits DRR minus one into a childhood term and an adult term, and splits the adult term according to whether the population has more or fewer people than its life table above each age. When the population crosses its life table once, from above, the crossing age separates the two. Sections~\ref{sec:deathrates} and~\ref{sec:crossing} set out the theory, Section~\ref{sec:japan} follows Japan through the transition, and Section~\ref{sec:pattern} tests the theory on the international data.

\subsection{Childhood and adult terms}\label{sec:deathrates}\label{sec:split}

Death rates fall with age from birth until about age 10 and rise for the rest of life, apart from a small hump in early adulthood, and so the death-rate schedule is in general neither nondecreasing nor nonincreasing as Proposition~\ref{prop:rates} requires. We therefore split the ages at the age $x$ at which death rates are lowest, and split the adult ages again according to whether the population has more or less than its life-table share above each age. We write $D^+=\max\{D,0\}$ and $D^-=\max\{-D,0\}$, so that $D=D^+-D^-$, and we call the ages at which $D>0$ ages of surplus and those at which $D<0$ ages of shortfall.

\begin{restatable}[The decomposition]{proposition}{propdecomp}\label{prop:decomp}
Suppose that $\mu$ is nonincreasing on $[0,x]$ and nondecreasing on $[x,\omega)$ for some age $x$, and that the CDR is finite. Then
\begin{equation}\label{eq:decomp}
\drr=1+\text{childhood term}+\text{adult surplus term}+\text{adult shortfall term},
\end{equation}
where
\[
\begin{gathered}
\text{childhood term}=e_0\int_{(0,x]}D\dd\mu,\\
\text{adult surplus term}=e_0\int_{(x,\omega)}D^+\dd\mu,\qquad\text{adult shortfall term}=-e_0\int_{(x,\omega)}D^-\dd\mu.
\end{gathered}
\]
The adult surplus term is nonnegative and the adult shortfall term nonpositive. Moreover, the following hold.
\begin{enumerate}\itemsep0pt
\item[(a)] If the population is YTILT up to age $x$, the childhood term is nonnegative, and if it is OTILT up to age $x$, the childhood term is nonpositive.
\item[(b)] The adult term, the sum of the two adult terms, is nonpositive if the population is YTILT and nonnegative if it is OTILT. If $\mu$ is convex on $[x,\omega)$, the adult term is nonpositive if the population is FOYTILT and nonnegative if it is MOYTILT.
\end{enumerate}
\end{restatable}

The three terms are defined for every population, whatever the pattern of surplus and shortfall across its ages.

The childhood term is the crude rate minus the life-table rate, in units of $1/e_0$, of the schedule that follows the death rates up to age $x$ and stays at their lowest value above it. By part~(a) it is nonnegative when the population has at least its life-table share below each age up to $x$, as it typically does while births are growing, and it is larger the more steeply death rates fall over childhood. It can therefore be large early in the transition, when child mortality is high, and it shrinks as child mortality falls. Once fertility has fallen far enough for the population to have fewer children than its life table, the population is OTILT up to age $x$ and the childhood term is slightly negative.

The adult term is the same quantity over the adult age range. Part~(b) says that it is nonpositive in every population in a younger class, provided that the death schedule is increasing (or in the case of FOYTILT, increasing and convex). Death rates generally rise at an increasing rate over adult life, roughly exponentially \citep{preston2001}, so that the condition holds approximately in observed schedules (Appendix~\ref{app:data}). Part~(b) thus carries the results on the classes in Section~\ref{sec:classes} over to the adult ages, and a population in a younger class can have a DRR of at least one only through its childhood term.

\subsection{The crossing}\label{sec:crossing}

\begin{figure}[!htbp]
\centering
\includegraphics[width=0.62\textwidth]{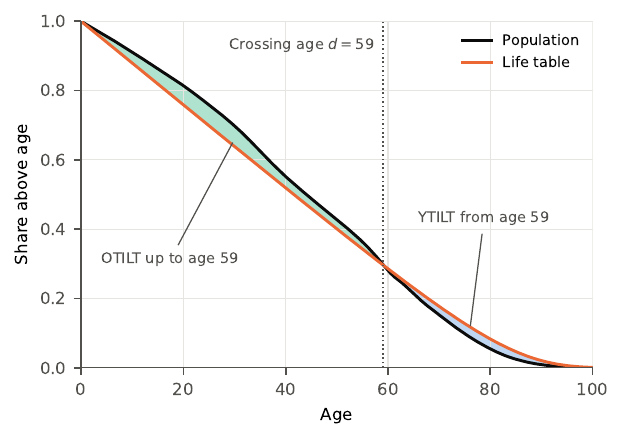}
\caption{Shares of the population and the life-table population above each age, Japan, 2007.}\label{fig:crossjapan}
\end{figure}

We say that the population \emph{crosses its life table from above} at age $d\in[0,\omega]$ if $D\ge0$ on $[0,d]$ and $D\le0$ on $[d,\omega]$, and we call the largest such $d$ the \emph{crossing age}. The population then has at least its life-table share above every age up to $d$ and at most its life-table share above every age beyond $d$, so that it is OTILT up to age $d$ in the sense of Definition~\ref{def:classes}. We also say that it is \emph{YTILT from age $d$}, since $D(v)\le0$ for every $v\ge d$. Figure~\ref{fig:crossjapan} shows an example, Japan in 2007, when the population had a larger share than its life table above each age up to 59 and a smaller share above each age beyond it.

Recall that in Figure~\ref{fig:japan0}(b) the Japanese MAR crossed one at exactly the point where the age distribution ceased to be FOYTILT. The following proposition shows that this is not a coincidence.

\begin{restatable}[A single crossing]{proposition}{propsingle}\label{prop:single}
Suppose that the population crosses its life table from above at age $d$. Then it is FOYTILT if and only if its mean age is at most $\E[A]$, and it is MOYTILT if and only if it is OTILT.
\end{restatable}

A population that crosses its life table from above is therefore in exactly one of four positions, which come in a natural order. It is YTILT when $D\le0$ at every age, and FOYTILT only when the crossing age is positive but the mean age is at most $\E[A]$. It is in no class when the mean age exceeds $\E[A]$ but the crossing age is below $\omega$, and OTILT when the crossing age is $\omega$. We say that a population \emph{ages past its life table} when its crossing age rises. As the crossing age rises and the mean-age gap turns positive, the population moves along this sequence. If $D$ rises at every age up to the old crossing age, the crossing age cannot fall, whatever happens at older ages, since $D$ then stays nonnegative at all of those ages.

The crossing also settles how the adult ages divide between the two adult terms of Proposition~\ref{prop:decomp}. When $d\le x$ no adult age is an age of surplus, so that the adult surplus term is zero. When $d>x$ the adult surplus term comes from the ages between $x$ and $d$ and the adult shortfall term from the ages above $d$. The population is then OTILT up to age $x$, so that by Proposition~\ref{prop:decomp}(a) the childhood term is nonpositive.

\subsection{The decomposition in Japan}\label{sec:japan}

The theory suggests an account of the DRR over the demographic transition in two phases. In the first phase the DRR falls. The childhood term shrinks as childhood mortality and fertility fall, and the adult shortfall term deepens, since falling mortality ages the life table first while the population still reflects the high fertility of the recent past. In the second phase the DRR rises, as the population ages past its life table and a crossing appears and moves to older ages, so that the adult shortfall term shrinks and the adult surplus term grows. We first follow Japan through both phases and then test the account on the 161 countries and areas of the main sample.

\begin{figure}[!htbp]
\centering
\includegraphics[width=0.8\textwidth]{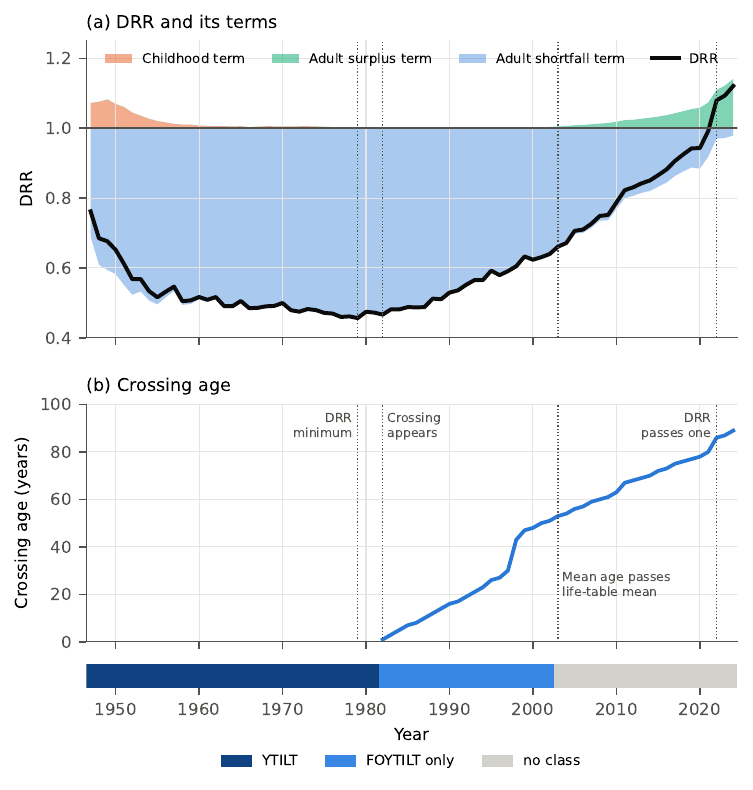}
\caption{DRR, its terms, the crossing age and the class up to age 100, Japan, 1947--2024.}\label{fig:japan}
\end{figure}

Figure~\ref{fig:japan} shows the DRR and its three terms for Japan, together with the crossing age. In the postwar decades mortality fell rapidly, so that the life table aged faster than the population, and the adult shortfall term deepened and pulled the DRR down. The childhood term partly offset it, but it shrank as fertility and child mortality fell, and it was negligible from about 1960 onwards. In 1982 a crossing from above appeared at the youngest ages, as births fell. In 1988 it passed the age at which death rates are lowest, about 10 in Japan, and so left childhood. Until then the crossing affected only the childhood term, which it reduced by at most 0.001, and from then on the adult ages below the crossing added to the adult surplus term. The crossing age then rose to 51 in 2002, 63 in 2010, 72 in 2015, 78 in 2020 and 89 in 2024, by about two years of age in each calendar year, as the population aged past its life table. The strip beneath the panels shows that Japan left the class YTILT up to age 100 in 1982, when the crossing appeared. Japan has crossed its life table once from above in every year since then, and, as Proposition~\ref{prop:single} implies, it left the class FOYTILT in 2003, when its mean age passed that of its life table at 53.

\subsection{The decomposition across countries}\label{sec:pattern}

We now test this account on the 161 countries and areas of the main sample, measuring $x$, $d$ and the terms as described in Appendix~\ref{app:data}. We first describe the patterns of $D$ in the data, then follow the fall of the DRR as life expectancy rises and its rise once a crossing appears.

\label{sec:patterns}%
In the main sample $x$ has a median of 10 years, and 90 per cent of country-years have $x$ between 7 and 13. The \emph{default pattern} is the one in which the population crosses its life table from above at an age $d<\omega$. It includes two cases (Table~\ref{tab:crossings}). In 9,180 country-years, 77 per cent of the total, the population has fewer people than its life table above every age, so that $d=0$ and the adult surplus term is zero. In 1,555 the population crosses its life table from above at an age between 0 and 100, as Japan has since 1982, and the median crossing age is 30. Together these are 90.1 per cent of country-years. The rest fall into three other patterns. In 17 country-years, all years of crisis mortality, the population has more people than its life table above every age. The others have either several crossings or one crossing with the shortfall first. The latter is almost always a thin surplus at the very oldest ages, with a median crossing age of 96, and happens mostly where mortality is high and WPP estimates more people at the oldest ages than the period life table implies. For these two patterns the decomposition~\eqref{eq:decomp} still holds, but no single crossing age separates the surplus from the shortfall.

\begin{table}[!htbp]
\centering
\small
\caption{Patterns of $D$, main sample, 1950--2023.}\label{tab:crossings}
\begin{tabular}{@{}lrrrrr@{}}
\toprule
Pattern of $D$ & Country- & Median & Median & DRR at & Since\\
 & years & $e_0$ & DRR & least one & 2000\\
 & & (years) & & (\%) & (\%)\\
\midrule
\emph{Default pattern}\\
\quad Shortfall at every age & 9,180 & 61.8 & 0.626 & 3.9 & 27.0\\
\quad One crossing from above & 1,555 & 77.0 & 0.751 & 7.0 & 68.6\\
\emph{Other patterns}\\
\quad Surplus at every age & 17 & 22.2 & 1.116 & 94.1 & 52.9\\
\quad One crossing, shortfall first & 699 & 52.0 & 0.831 & 11.4 & 13.3\\
\quad Several crossings & 463 & 70.9 & 0.884 & 19.7 & 47.7\\
\bottomrule
\end{tabular}
\end{table}

\label{sec:bands}%
Table~\ref{tab:bands} shows the means of the DRR and its terms by level of life expectancy. The means of the terms add up, with one, to the mean DRR. A crossing above $x$ means that the crossing age $d$ exceeds $x$. Where life expectancy is at most 40 years, the childhood term, 0.21 on average, offsets the adult shortfall term, $-0.21$, and the mean DRR is 1.01. As life expectancy rises to between 60 and 70 years, the childhood term falls to 0.05 and the adult shortfall term deepens to $-0.51$, so that the mean DRR falls to 0.55. Over this whole range a crossing above $x$ is rare, appearing in at most 4 per cent of country-years. Across these bands the life-table population is older the higher the life expectancy. The population, whose age distribution still reflects the high fertility of the recent past, is older too but by less, so that the adult shortfall term deepens up to the 60--70 band. Above 70 years the crossing becomes common, in 27 per cent of country-years between 70 and 80 years and 77 per cent above 80 years. The adult shortfall term then becomes shallower, $-0.38$ above 80 years, and the adult surplus term grows, so that the mean DRR rises again to 0.63. The population is YTILT up to age $x$ in almost all country-years with a life expectancy below 70 years, but in only 16 per cent of those above 80 years. By then fertility has fallen, and the population has fewer children than its life table.

\begin{table}[!htbp]
\centering
\small
\caption{The DRR and its terms by life expectancy, main sample, 1950--2023.}\label{tab:bands}
\begin{tabular}{@{}lrrrrrrrr@{}}
\toprule
$e_0$ & Country- & DRR & YTILT & Crossing & \multicolumn{4}{c}{Mean}\\
\cmidrule(l){6-9}
(years) & years & below & up to & above & DRR & Childhood & Adult & Adult\\
 & & one (\%) & $x$ (\%) & $x$ (\%) & & term & surplus & shortfall\\
\midrule
40 or less & 698 & 46.8 & 97.7 & 1.4 & 1.008 & 0.214 & 0.003 & $-0.209$\\
40--50 & 1,751 & 93.8 & 99.9 & 0.0 & 0.898 & 0.228 & 0.000 & $-0.329$\\
50--60 & 2,282 & 99.9 & 99.9 & 0.1 & 0.698 & 0.160 & 0.000 & $-0.461$\\
60--70 & 3,166 & 98.9 & 94.4 & 3.1 & 0.545 & 0.052 & 0.001 & $-0.508$\\
70--80 & 3,480 & 96.3 & 63.9 & 26.8 & 0.593 & 0.006 & 0.005 & $-0.418$\\
Over 80 & 537 & 98.5 & 16.2 & 76.7 & 0.628 & 0.000 & 0.005 & $-0.376$\\
\bottomrule
\end{tabular}
\end{table}

\begin{figure}[!htbp]
\centering
\includegraphics[width=\textwidth]{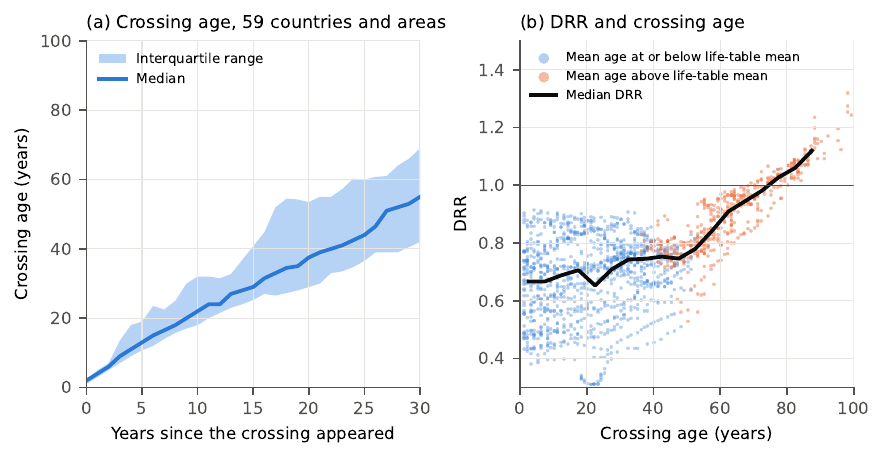}
\caption{The crossing, main sample. (a) Crossing age by years since the crossing appeared. (b) DRR by crossing age.}\label{fig:crossing}
\end{figure}

\label{sec:rise}\label{sec:crossingdrr}%
In 59 countries and areas of the main sample a crossing appears and then persists, in the sense that the crossing age is positive in at least 80 per cent of the following years, of which there are at least five. The crossing age is positive when the population has at least its life-table share above age 1, that is, when the share of the population under age 1 is no larger than that of its life table. Since this definition uses the years after the appearance, the 59 are selected with hindsight, and Table~\ref{tab:event} describes their course. It follows these populations from 30 years before the appearance to 30 years after it, with a dash where the median country-year has no crossing. Figure~\ref{fig:crossing}(a) shows the median and interquartile range of the crossing age, for as long as at least 30 of the 59 are observed. The crossing appears at the youngest ages, at a median age of 2, as births fall, much as it did in Japan in 1982. It then rises steadily, to a median of 22 after 10 years, 37.5 after 20 years and 55 after 30 years. In all 51 countries and areas with at least 10 years of data after the appearance the fitted linear trend of the crossing age was upward. Its median slope was 1.7 years of age per calendar year, against about two in Japan.

Within each country, the DRR rose by a median of 0.04 over the 10 years after the appearance, 0.09 over 20 years and 0.11 over 30 years, and it rose over 30 years in 26 of the 31 countries observed that long. This is in line with Figure~\ref{fig:crossing}(b), which shows the DRR rising with the crossing age across all country-years with one crossing from above. In Table~\ref{tab:event} the median adult shortfall term became shallower, from $-0.32$ to $-0.18$, while the median adult surplus term stayed below 0.01, since the ages just below a crossing that is still young are ages at which death rates rise slowly. The median mean-age gap passed zero about 20 years after the appearance, long before the death rate gap disappears.

\begin{table}[!htbp]
\centering
\small
\caption{The appearance of the crossing, 59 countries and areas, main sample.}\label{tab:event}
\begin{tabular}{@{}lrrrrrrr@{}}
\toprule
Years since the & Countries & Crossing & DRR & Adult & Adult & Mean-age & $e_0$\\
crossing appeared & and areas & age & & surplus & shortfall & gap (years) & (years)\\
\midrule
$-30$ & 49 & -- & 0.561 & 0.000 & $-0.475$ & $-8.2$ & 67.7\\
$-20$ & 59 & -- & 0.588 & 0.000 & $-0.421$ & $-5.9$ & 70.1\\
$-10$ & 59 & -- & 0.637 & 0.000 & $-0.366$ & $-4.7$ & 71.5\\
0 & 59 & 2 & 0.680 & 0.000 & $-0.320$ & $-3.5$ & 74.4\\
10 & 49 & 22 & 0.726 & 0.001 & $-0.274$ & $-1.8$ & 75.0\\
20 & 40 & 37.5 & 0.793 & 0.002 & $-0.207$ & 0.0 & 76.6\\
30 & 31 & 55 & 0.836 & 0.008 & $-0.179$ & 1.5 & 78.1\\
\bottomrule
\end{tabular}
\end{table}

\section{Projections to 2100}\label{sec:projections}

\begin{figure}[!htbp]
\centering
\includegraphics[width=\textwidth]{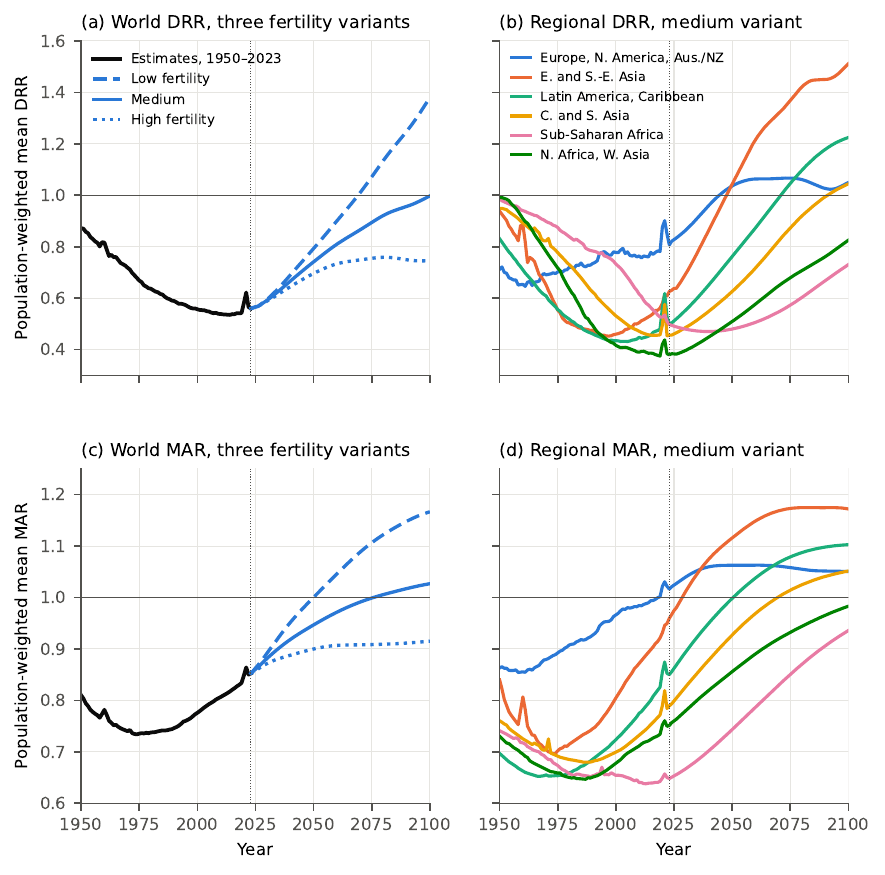}
\caption{Death rate ratio and mean-age ratio, estimates to 2023 and projections to 2100.}\label{fig:proj}
\end{figure}

The WPP 2024 projections give death rates and populations by single year of age to 2100 \citep{un2024}. We use the medium variant and the low and high variants, in which fertility is about half a child per woman below or above the medium. All three use the same death rates, so that the differences between them come from the age distributions alone. We apply the conventions of Section~\ref{sec:drr} to the projected death rates and populations, using all 236 countries and areas for population-weighted means and the main sample for counts. Figure~\ref{fig:proj} shows the world DRR, the population-weighted mean of the national DRRs, under the three variants, following on from the estimates for 1950--2023, and the DRR of each region under the medium variant. Under the medium variant the world DRR rises from 0.56 in 2024 to 0.74 in 2050, 0.87 in 2070 and 1.00 in 2100, or more exactly 0.997. The ratio of the world's projected deaths to the number that the national life expectancies predict is slightly lower, at 0.98 in 2100. Under the medium variant the DRR passes one in Europe, Northern America, Australia and New Zealand in 2045, in Eastern and South-Eastern Asia in 2048, in Latin America and the Caribbean in 2071 and in Central and Southern Asia in 2091. It stays below one up to 2100 in the other regions, where it reaches 0.73 in Sub-Saharan Africa. By 2100, 88 of the 161 countries and areas of the main sample have a DRR of at least one. Panels~(c) and~(d) show that the MAR passes one about two decades before the DRR, in 2076 for the world and in 2029, 2051 and 2070 in Eastern and South-Eastern Asia, Latin America and the Caribbean, and Central and Southern Asia.

The end of the over-prediction depends on fertility. Under the low variant the world DRR passes one in 2070 and reaches 1.38 in 2100, with 70 per cent of the world's population in countries with a DRR of at least one. Under the high variant it rises only to 0.76, in 2081, and is 0.75 in 2100, with 8.5 per cent of the world's population in such countries, since high fertility keeps populations \emph{younger than their life tables} at the oldest ages. Only Eastern and South-Eastern Asia, where the population has already aged most, passes one under all three variants. The projections rest on the assumptions of WPP about fertility, mortality and migration, and they do not allow for crises of the kind that raised the DRR in 2021. The low and high variants differ from the medium only in fertility, so they are scenarios and do not bound the uncertainty of the projections. The DRR depends most, however, on the population at the oldest ages, and everyone who will be over 80 in 2100 has already been born.

\section{Conclusion}\label{sec:conclusion}

The gap between the LDR and the CDR follows a pronounced pattern. \citet{liang2023} found that the LDR nearly always exceeds the CDR, and noted exceptions where life expectancy is very low or very high. We have shown that these exceptions mark the two ends of a single course, in which the gap first widens and then narrows over the demographic transition, so that the DRR first falls and then rises. In the typical case, mortality falls first and ages the life table faster than the population. Fertility then falls and ages the population, first at the youngest ages and then at progressively older ones. In the histories we examine, the DRR reaches and then exceeds one only after some decades, when the large cohorts born before the fall in fertility reach the old ages at which most deaths occur.

We have shown this pattern in the global data and in a detailed study of Japan, a large country at an advanced stage of its demographic transition. The WPP projections imply that much of the world will follow Japan, with the DRR passing one in more than half of the countries and areas by 2100 and reaching about one for the world as a whole. Sub-Saharan Africa stays well below one. The analysis rests on the theory of stochastic dominance, which provides a general framework for comparing the crude and life-table versions of other population measures, such as the prevalence of conditions that become more common with age.

As \citet{liang2023} point out, many users of life expectancy do not interpret it as demographers do. It is important that lay people understand that the CDR and the LDR serve different purposes. The CDR is the death rate of the actual population, and so it is the relevant measure for anything that depends on the current number of deaths, such as health care costs, which are concentrated in the last years of life \citep{zweifel1999}. The LDR summarizes current mortality free of the effects of age structure, which makes it a suitable measure for comparing mortality across populations and over time. We hope that this paper helps to clear up confusion about the meaning, behaviour and roles of the two measures, and provides a useful set of tools for studying similar demographic questions.

\section*{Notes and acknowledgements}

Please direct all correspondence to Alec Morton, Saw Swee Hock School of Public Health, National University of Singapore, 12 Science Drive 2, Singapore 117549, Singapore, or by email: \href{mailto:a.morton@nus.edu.sg}{a.morton@nus.edu.sg}.

\emph{Funding.} This work was funded by the National University of Singapore under the Academic Health Programme (AHP) through the POPUP project. AHP is a research programme administered and funded by the National University of Singapore (NUS) that supports projects which align with shared strategic objectives between National University Health System Pte Ltd (NUHS) and NUS for education, research and clinical translation. The funder had no role in the study design, analysis, interpretation, writing or the decision to submit.

\emph{Data availability statement.} The WPP 2024 estimates and projections are published by the United Nations Population Division in the \texttt{wpp2024} R package \citep{un2024,wpp2024pkg}. The Japanese data are from the Human Mortality Database \citep{hmd2025} under a CC BY 4.0 licence. A replication package containing the code that reproduces every number, table and figure in the paper, together with the Japanese data files, is available as ancillary files with this preprint.

\emph{Ethical approval.} The paper uses only published aggregate data on populations and deaths, so no ethical approval was required.

\emph{Declaration of generative AI use.} The concept and analysis plan are the author's own. During the preparation of this work the author interacted intensively with Claude Opus~5.5 (Anthropic) to draft and edit text, develop and check mathematical proofs, and search for and check the literature. Claude also wrote and ran the code that builds the life tables, classes and decomposition from the WPP and Human Mortality Database data, computes the projections and draws every figure in the paper, and it assembled the replication package. ChatGPT Sol~6.1 (OpenAI) reviewed a draft of the paper, checking the argument and the mathematics and rerunning the replication package, and the author adopted some of its suggestions. The author reviewed and edited the content as needed and takes full responsibility for the content of the published article.

\emph{Disclosure statement.} No potential conflict of interest was reported by the author.

\appendix
\setcounter{table}{0}
\renewcommand{\thetable}{A\arabic{table}}
\section{Proofs}\label{app:proofs}

Throughout, functions of age that differ only on a set of ages of total length zero have the same integrals against $c$ and against the density of $A$, and are treated as equal. Since $C'=c$, which is continuous on $[0,\omega)$, and $T'=-S$, the function $D$ of~\eqref{eq:D} is continuous on $[0,\omega]$ and absolutely continuous, with
\begin{equation}\label{eq:pf-Dprime}
D'(a)=-\Big\{c(a)-\frac{S(a)}{e_0}\Big\},
\end{equation}
and $D(0)=D(\omega)=0$. By~\eqref{eq:Jdef}, $J'=-D$ and $J(\omega)=0$. For a monotone schedule $y$ we use its right-continuous version, which differs from $y$ at no more than countably many ages and so has the same crude and life-table rates, and we write $\dd y$ for the measure that it defines on $(0,\omega)$.

\paragraph{Proof of~\eqref{eq:J}.} Equation~\eqref{eq:J} states that, for every age $v\in[0,\omega]$,
\[
J(v)=\int_v^\omega(a-v)c(a)\dd a-\E\big[(A-v)^+\big].\tag{\ref{eq:J}}
\]
Assume $v\in[0,\omega]$. By~\eqref{eq:D} and~\eqref{eq:Jdef},
\[
J(v)=\int_v^\omega\{1-C(a)\}\dd a-\int_v^\omega\frac{T(a)}{e_0}\dd a .
\]
Since $c$ integrates to one, $1-C(a)=\int_a^\omega c(u)\dd u$, and changing the order of integration, which Tonelli's theorem allows since the integrand is nonnegative, gives
\[
\int_v^\omega\int_a^\omega c(u)\dd u\dd a=\int_v^\omega c(u)\Big(\int_v^u\dd a\Big)\dd u=\int_v^\omega(u-v)c(u)\dd u .
\]
A member of the population aged $u$ is counted in the share above $a$ for every $a$ between $v$ and $u$, that is, $u-v$ times. In the same way, since $T(a)/e_0=\int_a^\omega S(u)/e_0\dd u$ and $S/e_0$ is the density of $A$, the second integral is $\int_v^\omega(u-v)S(u)/e_0\dd u=\E[(A-v)^+]$. Subtracting gives~\eqref{eq:J}. At $v=0$ it says that $J(0)$ is the mean age of the population minus $\E[A]$. \qed

\paragraph{Proof of~\eqref{eq:key}.} Equation~\eqref{eq:key} states that, if $y$ is a nonnegative schedule with a finite crude rate $\bar y$ and a finite life-table rate $\E[y(A)]$, and $y$ is nondecreasing or nonincreasing, then
\[
\bar y-\E[y(A)]=\int_{(0,\omega)}D(v)\dd y(v).\tag{\ref{eq:key}}
\]
Assume first that $y$ is nondecreasing. The value of $y$ at age $a$ is its value at birth plus its increments between birth and $a$, so that $y(a)=y(0)+\int_{(0,a]}\dd y(v)$. Since $c$ integrates to one, the crude rate is $\bar y=y(0)+\int_0^\omega c(a)\{y(a)-y(0)\}\dd a$. Substituting for $y(a)-y(0)$ and changing the order of integration, which Tonelli's theorem allows since $c$ and the increments of $y$ are nonnegative, gives
\[
\int_0^\omega c(a)\int_{(0,a]}\dd y(v)\dd a=\int_{(0,\omega)}\Big(\int_v^\omega c(a)\dd a\Big)\dd y(v)=\int_{(0,\omega)}\{1-C(v)\}\dd y(v).
\]
Hence $\bar y=y(0)+\int_{(0,\omega)}\{1-C(v)\}\dd y(v)$. The same argument for the life-table population, whose share aged $v$ or over is $\Pr(A\ge v)=T(v)/e_0$, gives $\E[y(A)]=y(0)+\int_{(0,\omega)}T(v)/e_0\dd y(v)$. Both integrals are finite, since $\bar y$ and $\E[y(A)]$ are finite. Subtracting the second expression from the first removes $y(0)$, and by~\eqref{eq:D} the integrand of the difference is $1-C(v)-T(v)/e_0=D(v)$, which gives~\eqref{eq:key}. The nonincreasing case follows by a similar argument. \qed

\proprates*

\paragraph{Proof of Proposition~\ref{prop:rates}.} (a) Assume the population is YTILT, so that $D\le0$ at every age by Definition~\ref{def:classes}. If $y$ is nondecreasing, its increments are nonnegative, and~\eqref{eq:key} gives $\bar y\le\E[y(A)]$. If $y$ is nonincreasing, its increments are nonpositive, and~\eqref{eq:key} gives $\bar y\ge\E[y(A)]$. Conversely, assume $\bar y\le\E[y(A)]$ for every nondecreasing $y$, and let $v\in(0,\omega)$. The schedule $y=\mathbf 1\{a\ge v\}$ is nondecreasing, with $\bar y=1-C(v)$ and $\E[y(A)]=T(v)/e_0$, so that $D(v)\le0$ by~\eqref{eq:D}. Since also $D(0)=D(\omega)=0$, the population is YTILT. Assume instead $\bar y\ge\E[y(A)]$ for every nonincreasing $y$. The schedule $y=\mathbf 1\{a<v\}$ is nonincreasing, with $\bar y=C(v)$ and $\E[y(A)]=1-T(v)/e_0$, so that again $D(v)\le0$, and the population is YTILT. The statements for OTILT, for both nondecreasing and nonincreasing $y$, follow in the same way.

(b) Assume the population is FOYTILT, so that $J\le0$ at every age, and let $y$ be nondecreasing and convex. Then $y$ is absolutely continuous on every interval $[0,b]$ with $b<\omega$, and its right derivative $y'$ is nonnegative and nondecreasing, so that $y'(v)=y'(0)+\int_{(0,v]}\dd y'(u)$. By~\eqref{eq:key}, $\bar y-\E[y(A)]=\int_0^\omega D(v)y'(v)\dd v$, and by Fubini's theorem, which applies since $\int|D|y'\le\int\{1-C+T/e_0\}y'=\bar y+\E[y(A)]-2y(0)<\infty$,
\[
\int_0^\omega D(v)y'(v)\dd v=y'(0)\int_0^\omega D(v)\dd v+\int_{(0,\omega)}\int_u^\omega D(v)\dd v\dd y'(u)=y'(0)J(0)+\int_{(0,\omega)}J(u)\dd y'(u),
\]
by~\eqref{eq:Jdef}. Both terms are nonpositive, so $\bar y\le\E[y(A)]$. Conversely, assume $\bar y\le\E[y(A)]$ for every nondecreasing convex $y$, and let $v\in[0,\omega)$. The schedule $y(a)=(a-v)^+$ is nondecreasing and convex, and by~\eqref{eq:J} its crude rate minus its life-table rate is $J(v)$, so that $J(v)\le0$. Hence the population is FOYTILT by Definition~\ref{def:classes}. The statements for MOYTILT follow in the same way. \qed

\propdecomp*

\paragraph{Proof of Proposition~\ref{prop:decomp}.} Let $\mu_1(a)=\mu(\min\{a,x\})$ and $\mu_2(a)=\mu(\max\{a,x\})$, so that $\mu=\mu_1+\mu_2-\mu(x)$. The schedule $\mu_1$ is nonincreasing and bounded by $\mu(0)$, and $\mu_2$ is nondecreasing and at most $\mu+\mu(x)$, so that both have finite crude and life-table rates. Since a constant has the same crude and life-table rates, $\cdr-1/e_0$ is the sum of the crude rate minus the life-table rate of $\mu_1$ and that of $\mu_2$, and by~\eqref{eq:key} these are $\int_{(0,\omega)}D\dd\mu_1$ and $\int_{(0,\omega)}D\dd\mu_2$. Multiplying by $e_0$ and using~\eqref{eq:drr} gives $\drr=1+e_0\int_{(0,x]}D\dd\mu+e_0\int_{(x,\omega)}D\dd\mu$, and writing $D=D^+-D^-$ in the second integral gives~\eqref{eq:decomp}. The adult term is $e_0\int_{(x,\omega)}D\dd\mu=e_0\int_{(0,\omega)}D\dd\mu_2$.

(a) Assume the population is YTILT up to age $x$, so that $D\le0$ on $[0,x]$ by Definition~\ref{def:classes}. The increments of $\mu$ on $(0,x]$ are nonpositive, so the childhood term is nonnegative. Assume instead that it is OTILT up to age $x$. Then $D\ge0$ on $[0,x]$, and the childhood term is nonpositive.

(b) Assume the population is YTILT. Then $D\le0$ at every age and the increments of $\mu_2$ are nonnegative, so the adult term is nonpositive. Assume instead that it is OTILT. Then $D\ge0$ at every age, and the adult term is nonnegative. If $\mu$ is convex on $[x,\omega)$, so that $\mu_2$ is nondecreasing and convex, and the population is FOYTILT, Proposition~\ref{prop:rates}(b) gives that the crude rate of $\mu_2$ is at most its life-table rate, so the adult term is nonpositive. If it is MOYTILT, the crude rate is at least the life-table rate, and the adult term is nonnegative. \qed

\propsingle*

\paragraph{Proof of Proposition~\ref{prop:single}.} Assume first that the mean age of the population is at most $\E[A]$, that is, $J(0)\le0$. On $[0,d]$, $J'=-D\le0$, so $J\le J(0)\le0$ there, and on $[d,\omega]$, $J(v)=\int_v^\omega D\le0$ because $D\le0$ on $[v,\omega]$. Hence $J\le0$ at every age, and the population is FOYTILT by Definition~\ref{def:classes}. Conversely, a FOYTILT population has $J(0)\le0$. Next assume that the population is MOYTILT, so that $J\ge0$ at every age. For $v\ge d$, $D\le0$ on $[v,\omega]$, so $J(v)=\int_v^\omega D\le0$, and therefore $J=0$ on $[d,\omega]$, so that $D=-J'=0$ on $(d,\omega)$. Together with $D\ge0$ on $[0,d]$, this gives $D\ge0$ at every age, and the population is OTILT. Conversely, an OTILT population is MOYTILT, since $J(v)=\int_v^\omega D$. \qed

\section{Data and computation}\label{app:data}

\paragraph{World Population Prospects.} Death rates by single year of age (both sexes, \texttt{mxB}) and population by single year of age (\texttt{pop}) were read from the data files \texttt{mx1dt} and \texttt{popAge1dt} of the \texttt{wpp2024} R package \citep{wpp2024pkg}, and published life expectancy and crude death rates from \texttt{e01dt} and \texttt{misc1dt}. Of the 237 countries and areas (location type 4), the Holy See has no population estimates by age. The annual population estimates refer to 31 December, so the age distribution in year $t$ was taken to be the average of those at the end of years $t-1$ and $t$. Life tables were built with $q_a=m_a/\{1+(1-a_a)m_a\}$, with $a_0$ the mean of the male and female formulas of \citet{andreev2015} and $a_a=1/2$ at ages 1 to 99, and with $L_{100+}=l_{100}/m_{100}$, so that $\sum_aL_am_a=1$ and the life-table rate of the death rates is exactly $1/e_0$. Life expectancy at birth from these life tables differs from that published in WPP by 0.004 years on average and by at most 0.11 years. The crude death rate, computed as the population-weighted mean of the death rates, differs from the published crude death rate by a median of 0.2 per cent, and by more than 2 per cent in 4.5 per cent of country-years, mostly small populations and those with heavy migration.

\paragraph{Classes.} The population shares and the life-table shares $L_a/e_0$ were spread over a grid of ages with a step of 0.1 years, uniformly within each year of age and, above age 100, in proportion to $e^{-m_{100}(a-100)}$ up to age 140. The population and its life-table population then have the same mean age above 100. With this convention the classes up to age 100 are the same as those at all ages in every WPP country-year. The functions $D$ and $J$ were computed on this grid as cumulative sums. A comparison was counted as nonnegative if it was at least $-10^{-9}$ times the larger of the two quantities compared at that age, so that the signs of small differences at the oldest ages are still detected.

\paragraph{The decomposition.} With $c_a$ the share of the population aged $a$, $s_a=L_a/e_0$ the share of the life-table population, for $a=0,\dots,100$, and $D_v=\sum_{a\ge v}(c_a-s_a)$ the share of the population aged $v$ or over minus that of the life-table population, summation by parts gives exactly
\[
\drr-1=e_0\sum_a(c_a-s_a)m_a=e_0\sum_{v=1}^{100}D_v\,(m_v-m_{v-1}),
\]
which is the single-year version of~\eqref{eq:key} with $y=\mu$. In each country-year $x$ was taken as the age below 30 at which $m_a$ is lowest, and the crossing age $d$ as the largest $v\ge0$ such that $D_u\ge-10^{-9}$ for every $u$ with $0<u\le v$, so that $d=0$ when $D_1<0$ and $d=100$ when $D_v\ge0$ at every $v$. The childhood term is the part of the sum from $v=1,\dots,x$, and the adult surplus and shortfall terms are the parts from the ages $v>x$ with $D_v>10^{-9}$ and with $D_v<-10^{-9}$. The three terms add up to $\drr-1$ to within $10^{-8}$ in every country-year. The adult surplus term is nonnegative whenever the death rate does not fall with age above $x$. In 17 country-years of the main sample the WPP death rates fall slightly at some adult ages, and the adult surplus term is then slightly negative, by at most 0.0005. A country-year is in the default pattern when $d<100$ and $D_v\le10^{-9}$ for every $v>d$. The population was counted as YTILT up to age $x$ if $D_v\le0$ for $v=1,\dots,x$. These single-year rules differ from the finer grid used for the classes in one country-year, Bangladesh in 1960, which has a shortfall at every single year of age but is in no class on the grid. Table~\ref{tab:crossings} therefore has one more country-year with a shortfall at every age than Table~\ref{tab:groups} has YTILT. Old years per head beyond $x$, $J(x)$, were computed by placing each single-year group at its midpoint and the open interval at $100+1/m_{100}$, which agrees with the mean-age gap at $x=0$ to within 0.0001 years.

\paragraph{The appearance of the crossing.} For each country or area, the appearance of the crossing is the first year $t$ such that $d>0$ in year $t$ and in at least 80 per cent of the years from $t$ to 2023, of which there are at least five. The rate of rise of the crossing age is the slope of a least-squares line of $d$ on calendar year over the years from the appearance, for the countries and areas with at least 10 such years.

\paragraph{Main sample and averages.} The main sample consists of the 161 countries and areas with a population of at least 1 million in 2023, according to the WPP estimates. A country is in the main sample for all years or for none. The population-weighted means in Sections~\ref{sec:intro}, \ref{sec:drr} and~\ref{sec:projections} use all 236 countries and areas and weight each by its mid-year population. Regions are the regions of the Sustainable Development Goals as coded in the \texttt{UNlocations} table of the \texttt{wpp2024} package, with Australia and New Zealand combined with Europe and Northern America as in the WPP grouping `Europe, Northern America, Australia, and New Zealand'.

\paragraph{Projections.} Projected populations by single year of age under the medium, low and high variants were read from \texttt{popprojAge1dt} (columns \texttt{popM}, \texttt{popF} and their \texttt{\_low} and \texttt{\_high} versions), and projected death rates from \texttt{mx1dt}, which gives the medium-variant death rates used in all three variants. The age distribution in 2024 was taken as the average of the estimate for the end of 2023 and the projection for the end of 2024, and the other conventions are those of the estimates. For 2023 the computation reproduces the DRR of the estimates exactly.

\paragraph{Japan.} Population exposures and the period life table, both sexes, by single year of age from 0 to 109 and an open interval at 110, were taken from the HMD \citep{hmd2025}. The life table was rebuilt from the published death rates $m_a$ and average years lived in the year of death $a_a$, with $L_{110+}=l_{110}/m_{110}$, so that the decomposition holds exactly. The classes were computed from the published shares $L_a/T_0$, with the conventions above and the open interval starting at 110. With the rebuilt life table the classes up to age 100 are the same in every year.

\section{Results for all countries and areas}\label{app:lists}

Table~\ref{tab:robust} compares the main results for all 236 countries and areas with those for the main sample and for the countries and areas with at least 5 million inhabitants, where both thresholds apply to the population in 2023. A country-year with a DRR of at least one follows the childhood route if its childhood term is at least as large as its adult surplus term, and the surplus route otherwise. The median DRR by crossing age refers to country-years with one crossing from above. The shares of the classes, the share in the default pattern and the relation between the crossing age and the DRR change little. The number of country-years with a DRR of at least one in which the adult surplus term outweighs the childhood term falls from 318 to 185, since Monaco, with 52 such country-years, and the Isle of Man, with 41, are not in the main sample. The list of countries and areas with a DRR of at least one in 2023 loses Monaco and five small territories, Montserrat, Niue, Saint Helena, Saint Pierre and Miquelon, and the United States Virgin Islands.

\begin{table}[!htbp]
\centering
\small
\caption{Main results by population size, 1950--2023.}\label{tab:robust}
\begin{tabular}{@{}lrrr@{}}
\toprule
 & All & At least & At least\\
 & & 1 million & 5 million\\
\midrule
Countries and areas & 236 & 161 & 127\\
Country-years & 17,464 & 11,914 & 9,398\\
DRR below one (\%) & 95.1 & 94.5 & 94.4\\
YTILT (\%) & 75.4 & 77.0 & 78.1\\
FOYTILT only (\%) & 12.9 & 11.4 & 11.2\\
No class (\%) & 11.5 & 11.4 & 10.5\\
Older classes (\%) & 0.2 & 0.2 & 0.2\\
Default pattern (\%) & 89.0 & 90.1 & 90.8\\
DRR at least one, childhood route & 541 & 471 & 396\\
DRR at least one, surplus route & 318 & 185 & 129\\
DRR at least one in 2023 & 16 & 10 & 6\\
Median DRR, crossing at 50--60 & 0.80 & 0.82 & 0.82\\
Median DRR, crossing at 70--80 & 1.02 & 1.02 & 1.02\\
Median DRR, crossing at 80--90 & 1.10 & 1.08 & 1.09\\
\bottomrule
\end{tabular}
\end{table}

The 21 country-years of the main sample in an older class are as follows. In years of heavy excess mortality from COVID-19, Bosnia and Herzegovina, Bulgaria, Cuba, Hungary, Latvia, Serbia and Ukraine in 2021 and Lithuania in 2022 were OTILT, and Belarus in 2020 and 2021, Georgia in 2021 and the Republic of Moldova in 2021 were MOYTILT only. In years with a life expectancy below 25 years, Cambodia in 1975 and 1976, the Central African Republic in 2009, the Democratic People's Republic of Korea in 1950 and 1951, the Republic of Korea in 1950 and Rwanda in 1994 were OTILT, and South Sudan in 1998 was MOYTILT only. The remaining case is Latvia in 1994, which was MOYTILT only. The DRR is at least one in all of them except the Democratic People's Republic of Korea in 1951. Outside the main sample, Martinique in 2021 and Monaco in every year from 2012 to 2023 were OTILT, the latter probably reflecting immigration at older ages.

\end{document}